\documentclass{aa}  
\usepackage[normalem]{ulem}
\usepackage{graphicx}
\usepackage{txfonts}
\usepackage{subcaption}         
\usepackage{lscape}             
\usepackage{placeins}           
                                
\usepackage[]{hyperref}

\usepackage{xcolor}
\usepackage{amsmath}
\usepackage{algorithm}
\usepackage{algpseudocode}

\begin{document}


   \title{Beyond a common grid: \\ non-LTE inversion of multi-resolution chromospheric datasets
   }

    \titlerunning{Multi-resolution non-LTE inversions of solar chromosphere}


   \author{A. Pastor Yabar
          \inst{1}
          \and
          J. de la Cruz Rodr\'{\i}guez
          \inst{1}
          \and
          M. Carlsson
          \inst{2,3}
          }

   \institute{Institute for Solar Physics, Dept. of Astronomy, Stockholm University,
              AlbaNova University Centre, 10691 Stockholm, Sweden\\
              \email{adur.pastor@astro.su.se}
             \and
             Rosseland Centre for Solar Physics, University of Oslo, P.O. Box 1029 Blindern, NO-0315 Oslo, Norway
             \and
             Institute of Theoretical Astrophysics, University of Oslo, P.O. Box 1029 Blindern, NO-0315 Oslo, Norway}

   \date{Received September 30, 20XX}


 \abstract
{Chromospheric inference benefits from combining complementary spectroscopic and polarimetric diagnostics, but their broad wavelength coverage often requires observations from multiple instruments with different spatial resolutions and samplings. Interpolating coarsely sampled observations onto a fine common grid does not add independent fine-scale information and may introduce spatially inconsistent local constraints during inversion.}
{We extend the non-LTE inversion code \texttt{STiC} to jointly invert observations with different native spatial resolutions and samplings using a spatially coupled, regularized, multi-resolution formalism.}
{Window-dependent linear operators represent instrumental degradation, geometric transformations, and area-weighted resampling, and are applied consistently to the synthetic profiles and their response functions. Using synthetic observations from a 3D rMHD atmosphere representative of coordinated IRIS, CRISP, and CHROMIS measurements, we compared a spatially undegraded baseline (\textsc{Ideal}), conventional interpolation onto a common fine grid (\textsc{Standard}), and operator-aware inversion on the native observational grids (\textsc{Coupled}).}
{The \textsc{Standard} inversion produced systematically larger spectral residuals than \textsc{Ideal}, whereas this increase was absent in \textsc{Coupled}. At layers dominated by the coarsely sampled Mg\,{\sc ii} diagnostics, \textsc{Coupled} recovered atmospheric structure and contrast closer to \textsc{Ideal}. The undegraded Mg\,{\sc ii} synthesis from \textsc{Standard} showed a severe spatial-power deficit, while \textsc{Coupled} retained substantially more power. Some differences also reflect the complete optimization configurations, including different regularization and smoothing treatments.}
{Multi-resolution non-LTE inversion provides a consistent framework for combining diagnostics with different native spatial samplings without treating interpolated fine-grid values as independent measurements. The approach may be especially useful when differently sampled diagnostics constrain overlapping atmospheric layers, although the quantitative outcome depends on the adopted weighting and regularization.}

   \maketitle
\nolinenumbers

\section{Introduction}
Diagnosing the physical properties of the solar chromosphere remains an extremely challenging task. The force balance in this layer is governed by a complex interplay between pressure gradients, magnetic forces, gravity, and inertial effects. Furthermore, balancing the chromospheric radiative energy losses requires the deposition of non-radiative energy through heating mechanisms whose relative contributions remain poorly constrained by numerical simulations and observations \citep[see, for example,][and references therein]{carlsson2019}. From an observational perspective, two factors hinder accurate inference of chromospheric plasma properties from spectroscopy and polarimetry. First, the radiation field is no longer tightly coupled to local thermodynamic conditions, so quantitative diagnostics require sophisticated non-LTE modeling. In practice, this entails accounting for atomic populations in statistical equilibrium and partial frequency redistribution \citep[among others, see, e.g.,][]{uitenbroek1989,leenaarts2006,sukhorukov2017}. Second, suitable chromospheric diagnostics are relatively scarce and distributed across a wide wavelength range \citep[see for instance Sect.~4 in][]{delacruzrodriguez2016}. Consequently, chromospheric constraints are often assembled by combining complementary spectroscopic and/or polarimetric observables from multiple lines and instruments, each with distinct spatial resolution, sampling, and noise properties. These differences must be handled carefully during inference to avoid introducing spatially inconsistent constraints. This motivates inversion methodologies that can jointly exploit complementary spectroscopic and polarimetric constraints while treating instrument-dependent spatial degradation self-consistently.

Observationally, one of the most accurate avenues for chromospheric diagnostics is the inversion of non-LTE radiative transfer using depth-stratified model atmospheres \citep{socasnavarro2000}. In this approach, a forward model computes emergent intensity (and, when available, polarization) from a line-of-sight (LOS) stratification of physical parameters (typically temperature, LOS velocity, and the magnetic-field vector), together with an additional thermodynamic parameter to close the system (e.g., gas pressure or density). An optimization algorithm then searches for the model atmosphere that best explains the observations. Examples of widely used non-LTE inversion codes include \texttt{NICOLE} \citealt{socasnavarro2015}, \texttt{SNAPI} \citealt{milic2018}, \texttt{STiC} \citealt{delacruzrodriguez2019a}, \texttt{DeSIRe} \citealt{ruizcobo2022}, \texttt{TIC} \citealt{li2022}, and the recent non-LTE upgrade of the \texttt{FIRTEZ-dz} code \citep{pastoryabar2019,2026A&A...710A.256V}. In most implementations, the inversion is performed independently for each spatial pixel and does not explicitly account for differential spatial degradation between spectral regions or instruments. Therefore, when observations from different facilities or spectral windows are combined, they are typically resampled onto a common spatial grid, with differences in the instrumental PSFs treated separately before the inversion. While this may be adequate when spatial resolution and sampling are similar, it can substantially reduce inference accuracy when they are not \citep[see, e.g.,][]{vissers2019}.

In recent years, several efforts have addressed the impact of limited spatial resolution and sampling on atmospheric inference. \cite{vannoort2012} introduced a formalism that incorporates the PSF consistently into both the forward modeling and the inverse problem. This approach was later reformulated and extended by \cite{delacruzrodriguez2019b} and \cite{delacruzrodriguez2024}, to include additional linear transformations beyond the PSF, such as different spatial grids and field-of-view (FOV) rotations, and spatio-temporal regularization terms. However, their implementation was limited to a simplified Milne--Eddington atmosphere, which has limited applicability to most chromospheric diagnostics because it cannot represent depth-dependent atmospheric stratification. In this work, we expand the multi-resolution, spatially coupled formalism of \cite{delacruzrodriguez2019b} within the widely used non-LTE inversion code \texttt{STiC} \citep{delacruzrodriguez2019a}. Here, ``multi-resolution'' denotes the consistent treatment within the forward and inverse problems of instrument-dependent image transformations that can be modeled as linear operators (e.g., convolution with a PSF and other linear mappings between spatial samplings). By incorporating these operators directly into the forward and inverse problems, the inversion is less likely to misattribute PSF-induced contrast and the mixing of neighboring structures to genuine atmospheric gradients. This enables complementary chromospheric observables with different spatial resolutions and samplings to be jointly inverted in their native observational domains, thereby avoiding spatially inconsistent fine-grid constraints.


\section{Methods}

\subsection{Numerical implementation}
\label{sect:methods}

\paragraph{Forward model.}
We employ the Stockholm inversion Code (\texttt{STiC}; \citealt{delacruzrodriguez2019a}) as the forward solver. Given atmospheric parameters $\boldsymbol\theta$ specified at user-defined depths (nodes), \texttt{STiC} computes emergent Stokes profiles and their finite-difference response functions. We refer to \citet{delacruzrodriguez2019a} for details of the radiative-transfer implementation and its limitations.

\paragraph{Vectorized forward model with spatial operators.}
For each spectral window $w$, let $\mathbf{y}_w$ denote the observed data stacked over all spatial pixels, wavelengths, and Stokes components, and let $\mathbf{F}_w(\boldsymbol\theta)$ denote the corresponding synthetic profiles computed on the model grid. We represent linear instrumental and observational effects by an operator $\mathbf{A}_w$ that maps the model-grid profiles to the resolution and sampling of the observations:
\begin{equation}
\label{eq:Aw_factor}
\mathbf{A}_w=\mathbf{S}_w\,\mathbf{M}_w\,\mathbf{P}_w,
\end{equation}

where $\mathbf{P}_w$ applies the spatial PSF on the model grid, $\mathbf{M}_w$ represents geometric transformations such as rotations and rubber-sheet corrections, and $\mathbf{S}_w$ maps the result onto the observational grid through pixel integration or resampling. We assume that $\mathbf{P}_w$ is spatially invariant within each spectral window.

The forward model for each window can then be written as
\begin{equation}
\label{eq:forward_operator}
\mathbf{f}_w(\boldsymbol\theta) \;=\; \mathbf{A}_w\,\mathbf{F}_w(\boldsymbol\theta).
\end{equation}

\paragraph{Resampling operator.}

The operator $\mathbf S_w$ maps the PSF-convolved and geometrically transformed synthetic images onto the observational grid. We implement it as an area-weighted, piecewise-constant integration over each output-pixel footprint, supporting non-integer scale factors. Its numerical construction, uncertainty properties, and comparison with interpolation schemes are described in Appendix~\ref{App:binning_algorithm}.

\paragraph{Merit function and regularization.}

Assuming independent Gaussian noise, we minimize the sum of the weighted data residuals and regularization penalties,
\begin{equation}
\label{eq:chi2_vector_reg}
\chi^2(\boldsymbol\theta) = \sum_w \left\| \mathbf{W}_w \left[ \mathbf{y}_w - \mathbf{A}_w\mathbf{F}_w(\boldsymbol\theta) \right] \right\|_2^2 + \sum_p \left\| \boldsymbol\Gamma_p(\boldsymbol\theta) \right\|_2^2.
\end{equation}
The diagonal weight matrix for spectral window $w$ is
\begin{equation}
\label{eq:weight_decomposition}
\mathbf{W}_w = \frac{\alpha_w}{\sqrt{N}}\, \mathbf{W}_{{\rm Stokes},w} \mathbf{W}_{{\rm noise},w},
\end{equation}
where $N$ is the total number of scalar data residuals across all spectral windows, including all evaluated spatial pixels, wavelength samples, and Stokes components. The diagonal matrix $\mathbf{W}_{{\rm noise},w}$ contains the inverse estimated uncertainty of each data sample, $\left(\mathbf{W}_{{\rm noise},w}\right)_{ii}=1/\sigma_{w,i}$, whereas $\mathbf{W}_{{\rm Stokes},w}$ contains the user-defined relative weights of the Stokes components. The empirical factor $\alpha_w$ controls the aggregate contribution of window $w$ to the optimization. It accounts jointly for differences in the numbers of wavelength and Stokes samples and for differences in the extent to which the spectral variability of each window can be represented by the adopted node configuration. These contributions were not estimated independently and are therefore represented by a single factor. The regularization residual associated with penalty $p$ is
\begin{equation}
\label{eq:regularization_residual}
\boldsymbol\Gamma_p(\boldsymbol\theta) = \frac{\beta_p}{\sqrt{M}}\, \boldsymbol\gamma_p(\boldsymbol\theta),
\end{equation}
where $\boldsymbol\gamma_p(\boldsymbol\theta)$ is the corresponding vector of scalar penalty residuals and $\beta_p$ is its regularization weight. The quantity $M=\sum_p M_p$ is the total number of scalar entries across all penalty vectors, with $M_p$ denoting the number of elements in $\boldsymbol\gamma_p$. The normalization by $1/\sqrt{M}$ prevents the overall scale of the regularization term from changing solely because more spatial pixels or finite differences are included.

\paragraph{Optimization with Levenberg--Marquardt.}
We minimize Eq.~\eqref{eq:chi2_vector_reg} using a Levenberg--Marquardt algorithm \citep{levenberg1944,marquardt1963}. For window $w$, the weighted residual and its Jacobian are 
\begin{equation}
\label{eq:residual_def}
\mathbf{r}_w = \mathbf{W}_w \left[ \mathbf{y}_w - \mathbf{A}_w\mathbf{F}_w(\boldsymbol\theta) \right],
\end{equation}
and
\begin{equation}
\label{eq:jacobian_def}
\mathbf{J}_w = \frac{\partial\mathbf{r}_w}{\partial\boldsymbol\theta} = -\mathbf{W}_w\mathbf{A}_w \frac{\partial\mathbf{F}_w(\boldsymbol\theta)} {\partial\boldsymbol\theta}.
\end{equation}
Thus, the response functions are propagated through the same spatial operator as the synthetic profiles. At each iteration, the parameter update $\delta\boldsymbol\theta$ is obtained from 
\begin{equation}
\label{eq:lm_system}
\left( \sum_w\mathbf{J}_w^{T}\mathbf{J}_w + \mathbf{L}^{T}\mathbf{L} \right)_{\lambda} \delta\boldsymbol\theta = -\sum_w\mathbf{J}_w^{T}\mathbf{r}_w - \mathbf{L}^{T}\boldsymbol\Gamma,
\end{equation}
where $(\ldots)_\lambda$ multiplies each diagonal element by $1+\lambda$. The regularization Jacobian is 
\begin{equation}
\label{eq:regularization_jacobian}
\mathbf{L} = \frac{\partial\boldsymbol\Gamma}{\partial\boldsymbol\theta} = \frac{1}{\sqrt{M}}\, \operatorname{diag}(\boldsymbol\beta) \frac{\partial\boldsymbol\gamma(\boldsymbol\theta)} {\partial\boldsymbol\theta}. 
\end{equation}
Here, $\boldsymbol\Gamma$ and $\boldsymbol\gamma$ stack the corresponding penalty vectors, and $\boldsymbol\beta$ contains each scalar weight $\beta_p$ repeated for every entry of penalty $p$.

\paragraph{Relation to pixel-by-pixel inversions.}
Equation~\eqref{eq:chi2_vector_reg} becomes pixel-separable when $\mathbf{A}_w=\mathbf{I}$, the model and observational grids coincide, and no spatial regularization is included. In this limit, the data and regularization Jacobians are block-diagonal with respect to the spatial pixels, which can therefore be optimized independently. Spatial coupling arises when $\mathbf{A}_w$ includes PSF convolution or other mappings for which the synthetic signal at an observed pixel depends on atmospheric parameters in neighboring model pixels \citep{vannoort2012}. Spatial Tikhonov regularization can further stabilize the coupled inversion by suppressing poorly constrained, high-frequency variations in the inferred parameters \citep{tikhonov1943stability,delacruzrodriguez2019b}.

\subsection{Synthetic observations}

We used a network-region snapshot from a 3D rMHD (radiative-MHD) simulation computed with \texttt{Bifrost} \citep{gudiksen2011}. The domain spans $12\times12$~Mm horizontally with an original sampling of $12\times12$~km per pixel. Vertically, it extends from 2.5~Mm below the average $\lg\tau_5=1$ level to 14.30~Mm above it, with grid spacing ranging from approximately 6 to 40~km. At $z=0$~Mm, the snapshot has $\langle|B_z|\rangle\approx77$~G and $\max(|B_z|)\approx1694$~G. We binned the atmosphere with a $2\times2$ boxcar kernel to reduce the computational cost and suppress structure below the effective model-grid scale, yielding a horizontal sampling of $24\times24$~km per pixel.

We synthesized Ca\,{\sc ii}~K, Ca\,{\sc ii}~8542~{\AA}, Mg\,{\sc ii}~h\&k and the neighboring subordinate triplet, Fe\,{\sc i}~6173~{\AA}, and the continuum near 4000~{\AA}. This setup is representative of coordinated CRISP and CHROMIS observations at the SST \citep{scharmer2003,scharmer2006,2026A&A...705A..55S} with IRIS data \citep{depontieu2014}. The Ca\,{\sc ii} and Mg\,{\sc ii} lines were synthesized in non-LTE using a five-level-plus-continuum Ca\,{\sc ii} atom similar to the models of \citet{shine1974}, \citet{uitenbroek1989}, and \citet{2009ApJ...694L.128L}, and an eleven-level-plus-continuum Mg\,{\sc ii} atom \citep{leenaarts2013a}.

\begin{table*} 
\caption{Forward-modeling setup for the adopted diagnostic windows. Pixel sizes are given as $\Delta x\times\Delta y$. The Mg\,{\sc ii}~h window and the Mg\,{\sc ii}~k window, including the subordinate triplet, share the same instrumental setup and spatial operators and are therefore grouped together. The 4000\,{\AA} continuum is represented by one wavelength sample without spectral convolution. The adopted IRIS spatial PSF is described in Appendix~\ref{App:iris_psf}.}
\label{tab:forward_modeling}
\centering          
\begin{tabular}{l c c c c c}     
\hline\hline       
 & \shortstack{Mg\,{\sc ii} (h; k + triplet)} & Ca\,{\sc ii}~K & 4000\,{\AA}\ cont. & Fe\,{\sc i}~6173~{\AA} & Ca\,{\sc ii}~8542~{\AA} \\
 & (IRIS) & (CHROMIS) & (CHROMIS) & (CRISP) & (CRISP) \\
\hline                    
Spectral resolving\\power $R$ & 50000 & 50000 & single-point & 120000 & 100000\\
(approx.) &  &  &  &  & \\
Pixel size\\$\Delta x\times\Delta y$ & 220$\times$105 & 24$\times$24 & 24$\times$24 & 33$\times$33 & 33$\times$33 \\
(km) &  &  &  &  &  \\
polarimetry  & No & No & No & Yes & Yes \\
$\mathbf{P}_w$\\(PSF operator) & PSF (0$^{\prime\prime}$.30) & $\mathbf{I}$ & $\mathbf{I}$ & $\mathbf{I}$ & $\mathbf{I}$ \\
$\mathbf{S}_w(s_x,s_y)$\\(resampling operator) 
& (9.23,4.61)
& $\mathbf{I}$ & $\mathbf{I}$ & (1.37,1.37) & (1.37,1.37) \\
$\mathbf{W}_{{\rm Stokes},w}$ \\ ($w_{I},w_{Q},w_{U},w_{V}$) & (1,) & (1,) & (1,) & (1,4,4,2) & (1,4,4,2) \\
Nominal continuum S/N & 1000 & 1000 & 1000 & 1000 & 1000 \\
$\alpha_{w}$ & 0.6 & 0.1 & 0.8 & 0.9 & 1.0\\
$\langle I_{{\rm ref},w}\rangle$ & $2.1237\times10^{-7}$ & $3.1201\times10^{-6}$ & $2.5737\times10^{-5}$ & $4.1918\times10^{-5}$ & $2.8437\times10^{-5}$ \\
$({\rm erg}\,{\rm cm}^{-2}\,{\rm s}^{-1}\,{\rm Hz}^{-1}\,{\rm sr}^{-1})$ &  &  & &  & \\
\hline                  
\end{tabular}
\tablefoot{Pixel sizes are rounded for display; resampling factors are calculated from the exact internal spatial scales.}
\end{table*}

We applied the spectral and spatial degradation summarized in Table~\ref{tab:forward_modeling}. In this experiment, $\mathbf{M}_w=\mathbf{I}$ for every window. An explicit spatial PSF is applied only to the IRIS Mg\,{\sc ii} windows, for which we assume the same wavelength-independent PSF throughout each window (Appendix~\ref{App:iris_psf}). The remaining windows include no additional optical PSF. The operators $\mathbf{S}_w$ retain Ca\,{\sc ii}~K and the 4000~{\AA} continuum at the model-grid sampling, while Mg\,{\sc ii}, Fe\,{\sc i}~6173~{\AA}, and Ca\,{\sc ii}~8542~{\AA} are mapped onto coarser observational grids.

After spectral and spatial degradation, we added independent Gaussian noise to each spatial, wavelength, and Stokes sample. For window $w$, the noise standard deviation is 
\begin{equation}
\sigma_w = \frac{\langle I_{{\rm ref},w}\rangle}{({\rm S/N})_w},
\end{equation}
where the reference intensities are listed in Table~\ref{tab:forward_modeling}. We adopted an optimistic nominal S/N of 1000 for all windows and Stokes components to prevent random noise from obscuring differences among the inversion strategies, particularly for weak polarization signals. Relative window contributions are instead controlled through $\mathbf{W}_{{\rm Stokes},w}$ and $\alpha_w$. The \textsc{Standard} and \textsc{Coupled} experiments use the same degraded native-grid noise realization. The \textsc{Coupled} inversion retains these data on their native grids, whereas the \textsc{Standard} data are interpolated onto the common fine grid, introducing correlations between neighboring noise samples without adding independent measurements. The \textsc{Ideal} experiment uses an independent realization generated with the same nominal S/N prescription after spectral degradation of the spatially undegraded profiles.

This experiment is intended to evaluate the coupled multi-resolution implementation using spectra with realistic spatial and spectral complexity, rather than to reproduce all effects relevant to observations. We consider only one rMHD snapshot and neglect effects such as full 3D PRD in Mg\,{\sc ii}~h\&k and non-LTE line formation in Fe\,{\sc i} \citep[see, e.g.,][]{leenaarts2013a,sukhorukov2017,bjorgen2018,shchukina2001,smitha2020,vissers2021}. Systematic inversions including full 3D radiative transfer are not currently computationally feasible \citep[see, e.g.,][]{stepan2022}.

\subsection{Inversion setup and experiments}

The depth dependence of each atmospheric parameter is represented by values at selected nodes, with interpolation or extrapolation between them. This parameterization cannot reproduce all the vertical structure present in the rMHD atmosphere. Additional assumptions, such as hydrostatic equilibrium, further limit direct point-by-point comparisons between the simulated and inferred atmospheres.

\begin{table*}
\caption{Node positions and regularization weights adopted for the three inversion strategies. Node positions are expressed on the $\lg\tau_5$ scale, and all penalties are Tikhonov-type. The \textsc{Coupled} inversion includes spatial regularization in addition to the line-of-sight penalties.}
\label{tab:inversion_setup}
\centering
\small
\begin{tabular}{l c p{7.0cm} c c c}
\hline\hline
Parameter & $N_{\rm nodes}$ & Node positions, $\lg\tau_{5}$ & $\beta_{\rm LOS}^{\rm I,S}$ & $\beta_{\rm LOS}^{\rm C}$ & $\beta_{\rm spatial}^{\rm C}$ \\
 \hline $T$ & 13 & $-9.00$, $-5.42$, $-4.83$, $-4.25$, $-3.67$, $-3.08$, $-2.50$, $-1.92$, $-1.33$, $-0.75$, $-0.17$, $0.42$, $1.00$ & 2.5 & 0.25 & 10 \\
 $v_{\rm LOS}$ & 11 & $-9.00$, $-5.30$, $-4.60$, $-3.90$, $-3.20$, $-2.50$, $-1.80$, $-1.10$, $-0.40$, $0.30$, $1.00$ & 10 & 1 & 1 \\
 $B_{\rm LOS}$ & 5 & $-6.00$, $-4.25$, $-2.50$, $-0.75$, $1.00$ & 10 & 1 & 1 \\
 $B_{\perp}$ & 3 & $-6.00$, $-2.50$, $1.00$ & 10 & 1 & 1 \\
 $B_{\rm azi}$ & 2 & $-9.00$, $1.00$ & 10 & 1 & 1 \\
 \hline
 \end{tabular}
\tablefoot{Superscripts I, S, and C denote the \textsc{Ideal}, \textsc{Standard}, and \textsc{Coupled} inversions. The \textsc{Coupled} LOS weights are ten times smaller because this configuration also includes spatial regularization; $\beta_{\rm spatial}^{\rm I,S}=0$.} \end{table*}

All experiments use the same node positions (Table~\ref{tab:inversion_setup}), Stokes weights, window-balancing factors, and nominal S/N prescription (Table~\ref{tab:forward_modeling}). The magnetic field is initialized using the weak-field approximation applied to Fe\,{\sc i}~6173~{\AA}. To reduce salt-and-pepper variability in the pixel-by-pixel experiments, the \textsc{Ideal} and \textsc{Standard} node maps are smoothed every 10 LM iterations with a two-dimensional Gaussian filter of one-pixel standard deviation; up to 20 additional LM iterations follow the final smoothing operation. This procedure promotes stable, spatially coherent solutions in an otherwise highly ill-posed pixel-by-pixel problem \citep[see, e.g.,][]{delacruzrodriguez2013}.

\paragraph{(\textsc{Ideal}) Spectral degradation only.}
As a baseline, we invert noisy, spectrally degraded profiles without spatial degradation. 

\paragraph{(\textsc{Standard}) Data-domain resampling to a common grid.}
We interpolate all spatially degraded observations onto the finest grid using bicubic interpolation, independently at each wavelength and Stokes component, before performing pixel-by-pixel inversions. This common practice does not add independent fine-grid information and is generally not equivalent to applying the corresponding spatial operators to the synthetic profiles because radiative transfer is non-linear \citep[see, e.g.,][]{vissers2019}.

\paragraph{(\textsc{Coupled}) Operator-aware, multi-resolution inversion.}
We retain each spatially degraded observation on its native grid and include the corresponding PSF and resampling operators in the forward and inverse problems.


\subsection{Scope of the comparison}
\label{sect:scope_comparison}

All experiments use the same node configuration, window-balancing factors $\alpha_w$, Stokes weights $\mathbf{W}_{{\rm Stokes},w}$, and nominal S/N prescription. The \textsc{Standard} and \textsc{Coupled} experiments also share the same degraded native-grid noise realization, whereas the \textsc{Ideal} experiment uses an independent realization with the same nominal S/N. Nevertheless, the residual structure differs among the strategies. The \textsc{Coupled} inversion evaluates each window on its native grid and therefore contains fewer scalar data residuals than the two fine-grid inversions, $N_{\textsc{Coupled}}<N_{\textsc{Standard}}=N_{\textsc{Ideal}}$. Coarsely sampled windows consequently make a smaller aggregate contribution, all else being equal. By contrast, interpolation in the \textsc{Standard} inversion increases the number of fine-grid values without adding independent measurements and introduces correlations between neighboring samples. Common per-sample weights therefore do not imply identical aggregate window contributions or equivalent information content across the three strategies.

\begin{figure*}
  \includegraphics[width=1.0\textwidth]{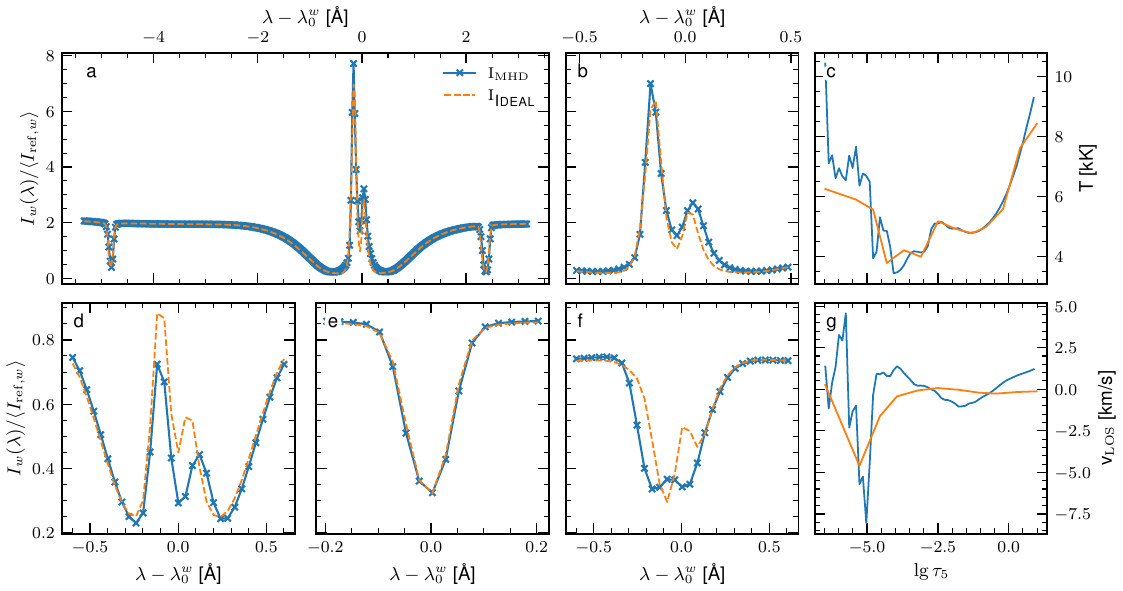}
  \caption{Panels a, b, d, e, and f show the observed synthetic (blue) and inverted synthetic (orange) spectra for the spectral windows Mg\,{\sc ii}~k, Mg\,{\sc ii}~h, Ca\,{\sc ii}~K, Fe\,{\sc i}~6173~{\AA}, and Ca\,{\sc ii}~8542~{\AA}, respectively, for the selected pixel ($(x,y)=(1.920, 9.744)$~Mm; see text). Panels c and g show the temperature and LOS velocity for that same pixel in the sensitivity region (as determined from the response functions; see Appendix~\ref{App:response_functions}).}
  \label{Fig:ideal_single_pixel_fit}
\end{figure*}

The optimization configurations also differ. The \textsc{Coupled} inversion includes spatial regularization and weaker LOS penalties, whereas the \textsc{Ideal} and \textsc{Standard} strategies include intermediate spatial smoothing. Although their LM updates remain pixel-separable, the complete \textsc{Ideal} and \textsc{Standard} optimization protocols therefore contain an explicit spatial operation. No ablation experiment isolates these choices from the multi-resolution operators. The results consequently compare complete inversion configurations and should not be attributed uniquely to the spatial operators.

The comparison is limited to one rMHD snapshot, one instrumental setup, one inversion configuration per strategy, and a nominal S/N of 1000. Moreover, the \textsc{Ideal} inversion fits spatially undegraded profiles, whereas the \textsc{Coupled} inversion fits profiles whose fine-scale variability has been reduced by PSF convolution and pixel integration. The degraded profiles may therefore be easier to reproduce with the adopted node-based, hydrostatic parameterization. Consequently, lower \textsc{Coupled} residuals do not by themselves imply more accurate recovery of the underlying rMHD atmosphere.


\section{Results and discussion}

\subsection{Spectral fit quality and information content}
\label{Sect:profiles}

To compare spectral agreement independently of the optimization weights, we define the window-normalized residual
\begin{equation}
\label{eq:window_residual}
\epsilon_{w,p}^{2} = \frac{1}{N_w} \sum_{i=1}^{N_w} \left[ \frac{O_{w,p,i}-S_{w,p,i}}{\sigma_w} \right]^2,
\end{equation}
where $O_{w,p,i}$ and $S_{w,p,i}$ are the input and fitted quantities at spatial pixel $p$, and $N_w$ is the number of evaluated wavelength and Stokes samples in window $w$. Under the adopted noise model, $\sigma_w$ is constant within each window but differs among windows. Unlike Eq.~\eqref{eq:chi2_vector_reg}, this diagnostic excludes $\alpha_w$, the Stokes weights, and the regularization penalties.

\subsubsection{Representative fit and atmospheric retrievability in the ideal configuration}

The adopted node configuration limits the vertical complexity that can be recovered from the available observables: too few nodes restrict the fit, whereas too many can produce poorly constrained or oscillatory stratifications. We therefore use a common regularized configuration across the FOV rather than tuning individual pixels.

Figure~\ref{Fig:ideal_single_pixel_fit} shows the \textsc{Ideal} inversion for a moderately challenging pixel whose window-normalized residual exceeds that of approximately 60\% of the FOV. The inversion reproduces the overall spectral structure, with the largest discrepancies in the chromospheric line cores. The fitted Mg\,{\sc ii}~h\&k cores are weaker than the input profiles, the Ca\,{\sc ii}~K core is stronger, and the Ca\,{\sc ii}~8542~{\AA} core is too narrow. The inferred temperature and LOS velocity stratifications recover the principal depth-dependent trends of the rMHD atmosphere but not its finer vertical structure, particularly the rapid velocity variations. Thus, even without spatial degradation, the spectra, node configuration, and regularization constrain the inversion to a smoothed atmospheric representation. We retain the same parameterization and observational weighting throughout the FOV and across all experiments rather than tuning individual pixels.

\subsubsection{Statistical comparison of spectral residuals}

\begin{figure*}
  \includegraphics{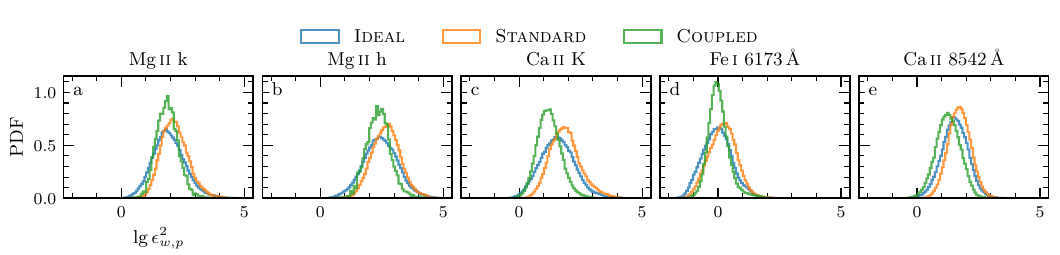}
  \caption{Window-normalized squared residual probability density functions for, from left to right, Mg\,{\sc ii}~k, Mg\,{\sc ii}~h, Ca\,{\sc ii}~K, Fe\,{\sc i}~6173~{\AA}\, and Ca\,{\sc ii}~8542~{\AA} spectral windows. Results for the \textsc{Ideal}, \textsc{Standard}, and \textsc{Coupled} inversions are shown in blue, orange, and green, respectively. The squared residuals are shown in decimal logarithm to accommodate the different residual ranges.}
  \label{Fig:statistical_observed_fits}
\end{figure*}

\begin{table*}
\caption{Summary of the window-normalized squared residual distributions. For each spectral window and inversion strategy, we report the median and the 16th--84th percentile interval. The quantity $R_{50}$ is the ratio between the median residual of the indicated inversion and that of the \textsc{Ideal} inversion. The quantity $P_{>\mathrm{Ideal}}$ is the probability that a residual randomly drawn from the indicated distribution is larger than one randomly drawn from the corresponding \textsc{Ideal} distribution.}
\label{tab:spectral_residuals}
\centering
\begin{tabular}{llccc}
\hline
\hline
Spectral window & Inversion & $q_{50}\,[q_{16},q_{84}]$ & $R_{50}$ & $P_{>\mathrm{Ideal}}$ \\
\hline
Mg\,{\sc ii}~k & \textsc{Ideal} & $80.65\,[20.16, 380.94]$ & -- & -- \\
  & \textsc{Standard} & $136.65\,[43.22, 516.06]$ & 1.69 & 0.61 \\
  & \textsc{Coupled} & $72.30\,[27.01, 197.99]$ & 0.90 & 0.47 \\
\hline
Mg\,{\sc ii}~h & \textsc{Ideal} & $282.27\,[58.97, 1400.78]$ & -- & -- \\
  & \textsc{Standard} & $480.68\,[125.60, 1764.17]$ & 1.70 & 0.60 \\
  & \textsc{Coupled} & $234.04\,[76.65, 668.66]$ & 0.83 & 0.46 \\
\hline
Ca\,{\sc ii}~K & \textsc{Ideal} & $35.58\,[7.34, 175.86]$ & -- & -- \\
  & \textsc{Standard} & $68.75\,[18.48, 294.68]$ & 1.93 & 0.63 \\
  & \textsc{Coupled} & $15.84\,[5.65, 49.89]$ & 0.45 & 0.35 \\
\hline
Fe\,{\sc i}~6173\,{\AA} & \textsc{Ideal} & $0.93\,[0.23, 3.58]$ & -- & -- \\
  & \textsc{Standard} & $1.59\,[0.41, 5.49]$ & 1.72 & 0.61 \\
  & \textsc{Coupled} & $0.97\,[0.43, 2.55]$ & 1.05 & 0.53 \\
\hline
Ca\,{\sc ii}~8542\,{\AA} & \textsc{Ideal} & $35.12\,[10.35, 116.12]$ & -- & -- \\
  & \textsc{Standard} & $52.75\,[18.73, 152.48]$ & 1.50 & 0.60 \\
  & \textsc{Coupled} & $18.43\,[6.01, 58.18]$ & 0.52 & 0.35 \\
\hline
\end{tabular}
\end{table*}

Figure~\ref{Fig:statistical_observed_fits} shows the distributions of $\lg(\epsilon_{w,p}^{2})$ for the five line windows; the single-sample 4000~{\AA} continuum is excluded. The \textsc{Standard} distributions are systematically shifted toward larger residuals than the \textsc{Ideal} distributions, whereas the \textsc{Coupled} distributions shift toward smaller residuals in four windows and remain close to \textsc{Ideal} for Fe\,{\sc i}~6173~{\AA}. Table~\ref{tab:spectral_residuals} summarizes the 16th, 50th, and 84th percentiles. Across all windows and percentiles, the \textsc{Standard}-to-\textsc{Ideal} ratios range from approximately 1.31 to 2.52.

To quantify the relative displacement of the distributions, we compute
\begin{equation}
\label{eq:probability_larger_residual}
P_{m,w} = P\left( \epsilon_{w,m}^{2} > \epsilon_{w,\textsc{Ideal}}^{2} \right), 
\end{equation}
where the two residuals are drawn independently from their respective distributions. Values above (below) $0.5$ indicate that method $m$ tends to produce larger (smaller) residuals than the \textsc{Ideal} inversion (a value of $0.5$ indicates no preferred ordering, but not necessarily identical distribution shapes). For \textsc{Standard}, $P_{m,w}=0.60$--$0.63$ in all windows, confirming a systematic displacement toward larger residuals. For \textsc{Coupled}, $P_{m,w}=0.35$--$0.53$; the Fe\,{\sc i} distribution remains close to \textsc{Ideal}, whereas the other windows are displaced toward smaller residuals.

The window-normalized residual measures post-inversion spectral agreement within each window and does not reproduce the weighted, regularized merit function. Because spatial samples are correlated by degradation, resampling, and the coherence of the atmosphere, the distributions are interpreted descriptively. They assess agreement with the profiles supplied to each inversion, not recovery of the underlying rMHD atmosphere, which is examined in Sect.~\ref{Sect:atmosphere}.

\begin{figure*} 
\includegraphics{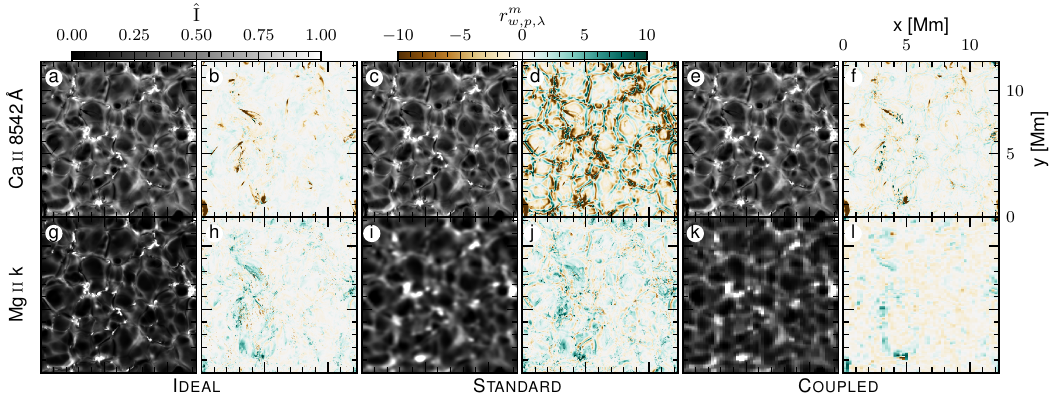} 
\caption{Monochromatic Ca\,{\sc ii}~8542~{\AA} intensity maps at $\Delta\lambda\approx-0.51$~\AA\ for the \textsc{Ideal}, \textsc{Standard}, and \textsc{Coupled} inversions [panels~(a), (c), and (e)], together with the corresponding uncertainty-normalized residuals [panels~(b), (d), and (f)]. The bottom row follows the same arrangement for Mg\,{\sc ii}~k at $\Delta\lambda\approx-2.94$~\AA. Both samples have FOV-median response-weighted optical depths close to $\langle\lg\tau_{5}\rangle=-1.85$; see the upper panel of Appendix~\ref{App:monochromatic_rfs}.} 
\label{Fig:monochromatic_observed_fits_low_ch}
\end{figure*} 

\begin{figure*} 
\includegraphics{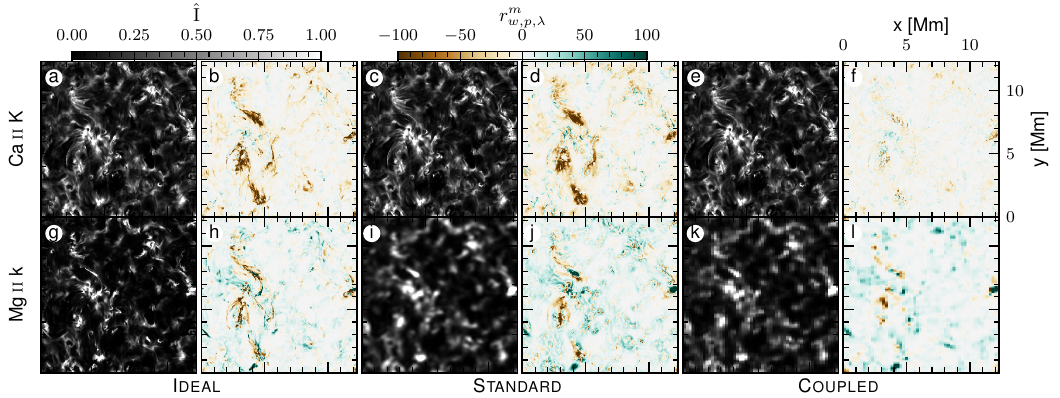} 
\caption{Same as Fig.~\ref{Fig:monochromatic_observed_fits_low_ch}, but for Ca\,{\sc ii}~K at $\Delta\lambda\approx-0.16$~\AA\ and Mg\,{\sc ii}~k at $\Delta\lambda\approx-0.36$~\AA. Mg\,{\sc ii}~k is shown as representative of the selected Mg\,{\sc ii} h and k samples, which have similar temperature responses over this optical-depth range. Both samples have FOV-median response-weighted optical depths close to $\langle\lg\tau_{5}\rangle=-4.05$; see the lower panel of Appendix~\ref{App:monochromatic_rfs}.} 
\label{Fig:monochromatic_observed_fits_upp_ch} 
\end{figure*} 

\subsubsection{Spatial distribution of the spectral mismatch} 

Figures~\ref{Fig:monochromatic_observed_fits_low_ch} and \ref{Fig:monochromatic_observed_fits_upp_ch} compare selected monochromatic intensity maps and their uncertainty-normalized residuals, 
\begin{equation} 
\label{eq:monochromatic_residual} 
r_{w,p,\lambda}^{m} = \frac{O_{w,p,\lambda}-S_{w,p,\lambda}^{m}} {\sigma_{w}}, 
\end{equation}
where $O_{w,p,\lambda}$ and $S_{w,p,\lambda}^{m}$ are the input and fitted intensities, respectively. The samples were selected from two temperature-sensitivity regimes identified from the response functions in Appendix~\ref{App:response_functions}. Near $\lg\tau_5\approx-1.6$, Mg\,{\sc ii}~k dominates the sensitivity, with the Ca\,{\sc ii}~8542~{\AA} contribution approximately two orders of magnitude smaller. Near $\lg\tau_5\approx-4$, Mg\,{\sc ii}~h\&k remain dominant, but the Ca\,{\sc ii} contributions increase to within approximately one order of magnitude. We therefore compare Mg\,{\sc ii}~k and Ca\,{\sc ii}~8542~{\AA} at $\langle\lg\tau_5\rangle\approx-1.85$, and Mg\,{\sc ii}~k and Ca\,{\sc ii}~K at $\langle\lg\tau_5\rangle\approx-4.05$. Here, $\langle\lg\tau_5\rangle$ is the FOV median of the center of gravity of the absolute monochromatic response function; further details are given in Appendix~\ref{App:monochromatic_rfs}.

Figure~\ref{Fig:monochromatic_observed_fits_low_ch} shows the Mg\,{\sc ii}-dominated lower-atmospheric regime. Because the coarsely sampled Mg\,{\sc ii}~k window dominates the temperature sensitivity, its fine-grid interpolation strongly influences the atmosphere shared by all diagnostics in the \textsc{Standard} inversion. The resulting residuals form spatially coherent structures around features resolved on the common grid, particularly in Ca\,{\sc ii}~8542~{\AA}. The Mg\,{\sc ii}~k residual magnitudes are comparable among the strategies, although their spatial organization differs, whereas the \textsc{Coupled} Ca\,{\sc ii}~8542~{\AA} residuals are smaller than the \textsc{Standard} residuals.

\begin{figure*} 
\includegraphics[width=1.0\textwidth]{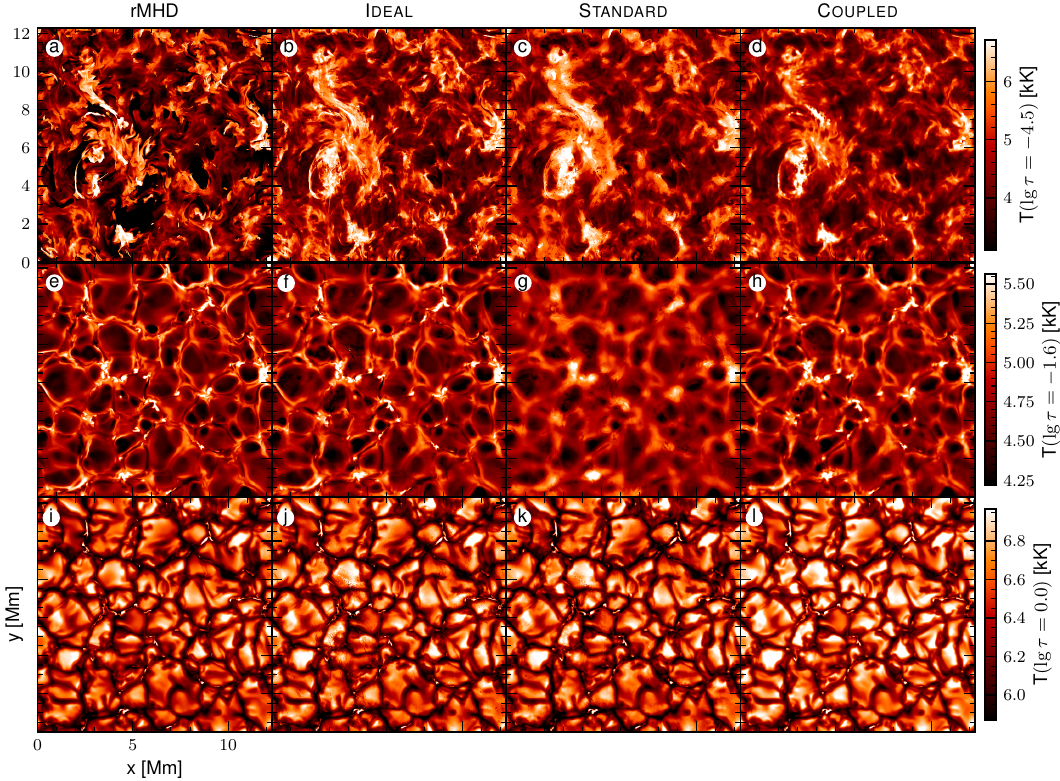}
\caption{Temperature maps at three optical depths, $\lg\tau_{5}=-4.5$, $-1.6$, and $0.0$, from top to bottom, for the rMHD atmosphere and the \textsc{Ideal}, \textsc{Standard}, and \textsc{Coupled} inversions, from left to right. The three layers span the photosphere to the chromosphere, from $\lg\tau_{5}=0$ to $\lg\tau_{5}=-4.5$. The intermediate layer, at $\lg\tau_{5}=-1.6$, is included as an illustrative stress case because its temperature sensitivity is strongly dominated by the coarsely sampled Mg\,{\sc ii}~k window.}
\label{Fig:isotau_maps_temp}
\end{figure*}

Figure~\ref{Fig:monochromatic_observed_fits_upp_ch} shows the upper-atmospheric regime, where Mg\,{\sc ii} remains dominant but the finely sampled Ca\,{\sc ii} diagnostics contribute more strongly. The broader distribution of temperature sensitivity reduces the influence of the interpolated Mg\,{\sc ii} information: the \textsc{Standard} residual structures are less extended than in the lower-atmospheric case, although enhanced Ca\,{\sc ii}~K residuals remain around fine-scale features. The \textsc{Coupled} residuals remain comparatively small in both windows.

Together, these examples show that the effect of data-domain resampling depends not only on the sampling disparity, but also on how diagnostic sensitivity is distributed among the windows. The differences among the strategies are spatially extended where the coarsely sampled Mg\,{\sc ii} window overwhelmingly dominates the temperature sensitivity, but become more localized where the finely sampled Ca\,{\sc ii} diagnostics contribute more strongly.


\subsection{Recovery of the atmospheric structure}
\label{Sect:atmosphere}

We compare each inferred map, $X_{\rm inv}$, with the corresponding rMHD map, $X_{\rm MHD}$, using the median absolute error (MAE), median bias ${\rm B}$, Spearman rank-correlation coefficient $\rho$, and regression slope $b$. These metrics quantify pointwise error, systematic offset, spatial rank correspondence, and contrast recovery, respectively. Because the inversion degrees of freedom are defined at the nodes, results at adjacent and inter-node optical depths are not independent; we therefore emphasize node positions and depths with appreciable diagnostic sensitivity.

\subsubsection{Thermodynamic and dynamic structure}
\label{Sect:atmospheric_comparison_tempvlos}

Figure~\ref{Fig:isotau_maps_temp} compares the temperature maps at $\lg\tau_5=-4.5$, $-1.6$, and $0.0$. All three inversions recover the principal spatial structures, but the \textsc{Standard} maps show less fine-scale structure and contrast at $\lg\tau_5=-4.5$ and $-1.6$. At $\lg\tau_5=-4.5$, the \textsc{Coupled} map appears closer to the rMHD reference than the \textsc{Ideal} result. This may reflect both the spatial regularization and the reduced fine-scale variability of the degraded profiles, which alter the optimization landscape relative to the \textsc{Ideal} inversion.

We first examine the stress case at $\lg\tau_5=-1.6$, where the temperature sensitivity is strongly dominated by Mg\,{\sc ii}~k (Appendix~\ref{App:response_functions}). The \textsc{Ideal}, \textsc{Standard}, and \textsc{Coupled} inversions yield $({\rm MAE},{\rm B},\rho,b) = (30~{\rm K},-10~{\rm K},0.98,0.98)$, $(70~{\rm K},-30~{\rm K},0.91,0.74)$, and $(40~{\rm K},-10~{\rm K},0.97,0.96)$, respectively. Although all MAEs remain small relative to the characteristic temperatures at this depth, the \textsc{Standard} inversion more than doubles the \textsc{Ideal} MAE. It also substantially compresses the temperature contrast, whereas the \textsc{Coupled} result remains close to the \textsc{Ideal} baseline in pointwise accuracy, spatial ordering, and contrast recovery.

\begin{figure}
\includegraphics[width=1.0\hsize]{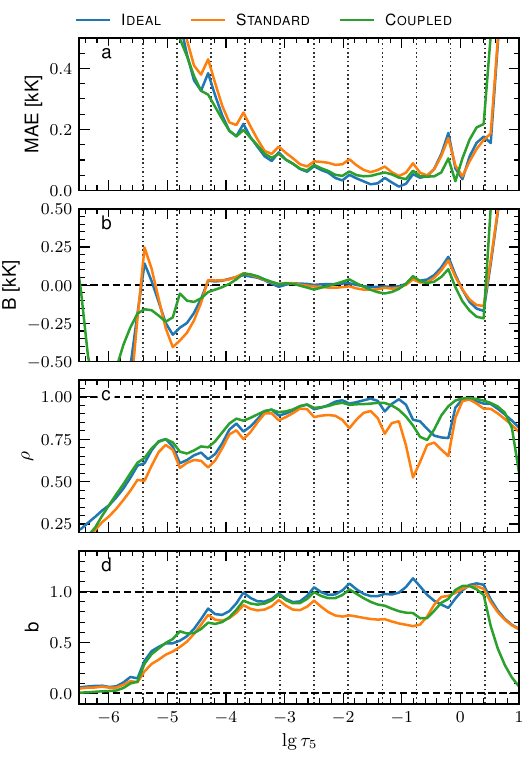}
\caption{Optical-depth variation of the temperature MAE, bias, Spearman coefficient $\rho$, and regression slope $b$, from top to bottom, for the \textsc{Ideal} (solid blue), \textsc{Standard} (solid orange), and \textsc{Coupled} (solid green) inversions. Node positions are highlighted with dotted slim vertical gray lines.}
\label{Fig:stat_depth_temp}
\end{figure}

Figure~\ref{Fig:stat_depth_temp} extends the comparison over optical depth. The \textsc{Coupled} inversion generally follows the \textsc{Ideal} rank correlation and regression slope more closely than the \textsc{Standard} inversion. Near the node at $\lg\tau_5=0.42$, however, \textsc{Coupled} shows a moderately larger MAE and more negative bias. Because $\rho$ and $b$ remain close to unity there, this difference primarily reflects a systematic temperature offset rather than a loss of spatial ordering or contrast.

The LOS velocity results are presented in Appendix~\ref{App:vlos_results}. All three strategies recover $v_{\rm LOS}$ less accurately than temperature because the adopted nodes cannot represent the rapid vertical variations of the rMHD atmosphere (Fig.~\ref{Fig:ideal_single_pixel_fit}). Their errors and biases are comparable, although \textsc{Coupled} generally improves the spatial rank correlation at the cost of stronger velocity-amplitude compression. Differences between \textsc{Ideal} and \textsc{Standard} are small.

\begin{figure*}
\includegraphics[width=1.0\textwidth]{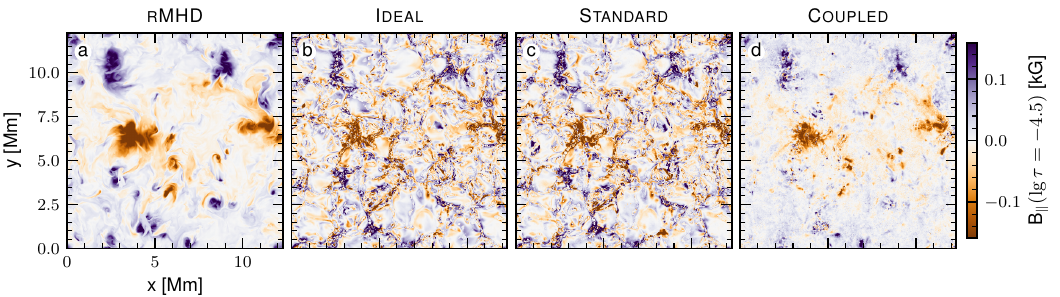}
\caption{Same as Fig.~\ref{Fig:isotau_maps_temp}, but for $B_{\rm LOS}$ at $\lg\tau_{5}=-4.5$. All panels use identical color limits.}
\label{Fig:isotau_maps_Bln}
\end{figure*}

\begin{figure}
\includegraphics[width=1.0\hsize]{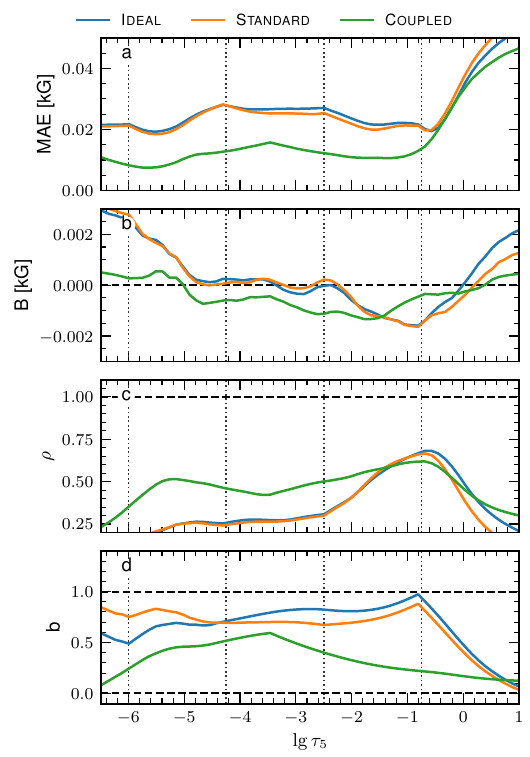}
\caption{Same as Fig.~\ref{Fig:stat_depth_temp}, but for $B_{\rm LOS}$.}
\label{Fig:stat_depth_Bln}
\end{figure}

\subsubsection{Magnetic-field structure}
\label{Sect:atmospheric_comparison_B}

We examine the magnetic field separately because the available diagnostics have substantially different magnetic sensitivities. The full-Stokes Fe\,{\sc i}~6173~{\AA} and Ca\,{\sc ii}~8542~{\AA} observations provide the most direct constraints. Figure~\ref{Fig:isotau_maps_Bln} compares $B_{\rm LOS}$ at $\lg\tau_5=-4.5$, where all three inversions show their weakest agreement with the rMHD reference within the constrained optical-depth range. At this depth, the \textsc{Ideal}, \textsc{Standard}, and \textsc{Coupled} inversions yield $({\rm MAE},{\rm B},\rho,b) = (26~{\rm G},0~{\rm G},0.26,0.67)$, $(26~{\rm G},0~{\rm G},0.25,0.70)$, and $(14~{\rm G},1~{\rm G},0.54,0.50)$, respectively. The similar \textsc{Ideal} and \textsc{Standard} results are consistent with the identical, near-fine-grid sampling of the two full-Stokes diagnostics. The \textsc{Coupled} inversion reduces the pointwise error, improves the spatial rank correspondence, and suppresses several structures absent from the rMHD map, but also produces stronger contrast compression. The result therefore represents a trade-off between spatial coherence, pointwise accuracy, and recovery of the full magnetic-field dynamic range.

Across most of the relevant optical-depth range, the \textsc{Coupled} inversion has lower MAE and higher $\rho$, while all three strategies retain biases of only a few gauss (Fig.~\ref{Fig:stat_depth_Bln}). Its generally lower regression slope indicates stronger compression of the recovered $B_{\rm LOS}$ contrast. This trade-off is consistent with spatial regularization suppressing poorly constrained variations while also smoothing genuine structure \citep{delacruzrodriguez2019b,morosin2020,delacruzrodriguez2024}. Because the regularization configurations differ, the lower MAE and higher rank correlation cannot be attributed uniquely to the spatial operators.

\subsection{Spatial-frequency content of the inversion inputs and outputs}

We compare the spatial-frequency content of the inversion inputs and the undegraded syntheses implied by the inferred atmospheres. After applying a separable two-dimensional Tukey taper with $\alpha=0.1$, we define the power of an intensity map $I$ as
\begin{equation}
\label{eq:spatial_power}
P(\boldsymbol{k}) = \left| \frac{\widetilde{I}(\boldsymbol{k})}{N_{\rm pix}} \right|^2,
\end{equation}
where $\widetilde{I}$ is the two-dimensional discrete Fourier transform and $N_{\rm pix}$ is the number of spatial samples. The spatial mean is not subtracted. One-dimensional spectra are obtained by averaging the available modes in common physical-frequency bins. For the anisotropically sampled native Mg\,{\sc ii} maps, frequencies between the two directional Nyquist limits therefore represent partial-annulus averages.

All maps cover the same physical FOV, and their frequency axes are calculated from their respective physical pixel sizes. The normalization by $N_{\rm pix}$ therefore gives consistent Fourier amplitudes across grids; for example, a constant image has the same normalized zero-frequency amplitude independently of its number of pixels.

At each spatial frequency, we define the 16th-percentile threshold of the \textsc{Ideal} power across wavelength samples as
\begin{equation} \label{eq:ideal_power_q16} Q_{16,w}^{\textsc{Ideal}}(k) = q_{16,\lambda} \left[ P_{\textsc{Ideal},w}(\lambda,k) \right]. \end{equation}
The fraction of wavelength samples from method $m$ below this threshold is 
\begin{equation} \label{eq:power_fraction_q16} f_{m,w}^{<Q_{16}}(k) = \frac{1}{N_{\lambda,w}} \sum_{\lambda} \mathbb{I} \left[ P_{m,w}(\lambda,k) < Q_{16,w}^{\textsc{Ideal}}(k) \right], \end{equation}
where $\mathbb{I}$ is the indicator function. We characterize the magnitude of the power difference using the median wavelength-matched ratio
\begin{equation}
 \label{eq:median_power_ratio}
 R_{P,50,m,w}(k) = {\rm median}_{\lambda} \left[ \frac{P_{m,w}(\lambda,k)} {P_{{\textsc{Ideal}},w}(\lambda,k)} \right]. 
\end{equation}
Larger $f_{m,w}^{<Q_{16}}$ and smaller $R_{P,50,m,w}$ indicate a more widespread and stronger power deficit relative to \textsc{Ideal}, respectively.

\begin{figure*}
\includegraphics[width=1.0\textwidth]{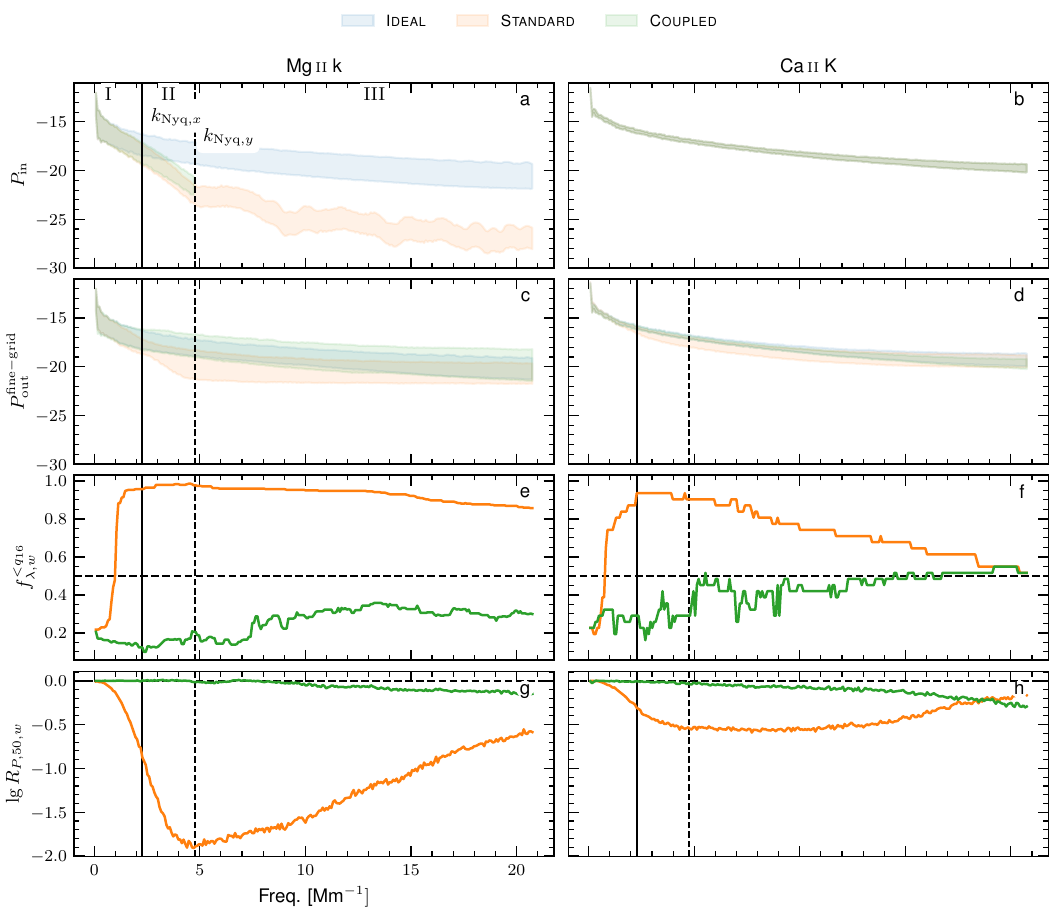}
\caption{Azimuthally averaged spatial power spectra for the Mg\,{\sc ii}~k (left) and Ca\,{\sc ii}~K (right) windows. The first row shows the inversion inputs, and the second shows the undegraded fine-grid syntheses implied by the inferred atmospheres; the \textsc{Coupled} syntheses are evaluated before applying the spatial operators. Shaded regions indicate the minimum--maximum range across wavelength samples for \textsc{Ideal} (blue), \textsc{Standard} (orange), and \textsc{Coupled} (green). The third row shows $f_{m,w}^{<Q_{16}}$, with a three-bin running median applied for display, and the fourth shows $R_{P,50,m,w}$. Vertical lines mark the directional Nyquist frequencies of the native Mg\,{\sc ii} sampling. Region~I contains all Fourier directions, Region~II only part of each annulus, and Region~III no independently sampled Mg\,{\sc ii} information. Any \textsc{Standard} input power in Region~III reflects interpolation rather than independently sampled information.}\label{fig:observables_power_spectra}
\end{figure*}

\paragraph{Inversion inputs.}
The \textsc{Ideal} input retains the full numerically resolved spatial-frequency content of the undegraded fine-grid spectra. The \textsc{Standard} and \textsc{Coupled} Mg\,{\sc ii} inputs are first convolved with the instrumental PSF and sampled on the native anisotropic grid. \textsc{Standard} then interpolates these data onto the fine grid, increasing the number of spatial samples without adding independent information beyond the native sampling limits. \textsc{Coupled} retains the native grid: Region~I contains all Fourier directions, Region~II only part of each annulus, and Region~III no independently sampled Mg\,{\sc ii} information. The Ca\,{\sc ii}~K input is identical in all three strategies because it is supplied on the fine grid without additional spatial degradation. Differences among the inferred Ca\,{\sc ii}~K syntheses therefore arise from the other diagnostics, atmospheric coupling, regularization, and optimization.

\paragraph{Inferred fine-grid syntheses.}

The second row of Fig.~\ref{fig:observables_power_spectra} shows the undegraded fine-grid syntheses implied by the inferred atmospheres. For \textsc{Coupled}, these profiles are evaluated before applying the window-dependent spatial operators.

For Mg\,{\sc ii}~k, more than half of the \textsc{Standard} wavelength samples lie below the \textsc{Ideal} 16th-percentile threshold over $0.97\lesssim k\leq20.83~{\rm Mm}^{-1}$. The median power ratio ranges from $\lg R_{P,50}\approx-2.0$ to $-0.5$, corresponding to approximately 1--30\% of the \textsc{Ideal} power. The \textsc{Coupled} synthesis remains substantially closer to \textsc{Ideal}: $f_{\textsc{Coupled},{\rm Mg\,II\,k}}^{<Q_{16}}<0.3$ throughout the frequency range, and its median power ratio declines only at $k\gtrsim10~{\rm Mm}^{-1}$, reaching approximately 70\% of the \textsc{Ideal} power at the highest frequencies.

The Ca\,{\sc ii}~K synthesis shows a similar but weaker deficit. For \textsc{Standard}, more than half of the wavelength samples fall below the \textsc{Ideal} threshold over most frequencies above $k\approx0.97~{\rm Mm}^{-1}$, while $\lg R_{P,50}\gtrsim-0.6$, corresponding to at least 25\% of the \textsc{Ideal} power. For \textsc{Coupled}, the fraction below the threshold approaches $0.5$ only above $k\approx9~{\rm Mm}^{-1}$, and $\lg R_{P,50}$ reaches a minimum of approximately $-0.30$, or 50\% of the \textsc{Ideal} power. Its frequency dependence resembles that of the \textsc{Coupled} Mg\,{\sc ii}~k synthesis.

The reduced Ca\,{\sc ii}~K power in the \textsc{Standard} synthesis indicates that interpolated constraints from coarser windows affect even diagnostics whose inputs are not spatially degraded. Although the interpolated Mg\,{\sc ii} maps are defined on the fine grid, their high-frequency components are not independently constrained by the native observations. The \textsc{Coupled} inversion avoids treating these values as independent local constraints by comparing each window in its native domain. Its smaller residual power deficit may reflect spatial regularization and joint atmospheric coupling, whose contributions cannot be isolated here. Regularization weights must therefore balance the suppression of poorly constrained fluctuations against preservation of genuine spatial structure.

Within the adopted weighting and regularization configuration, the \textsc{Coupled} inversion preserves the \textsc{Ideal} spatial-power distribution more closely than \textsc{Standard}, particularly for Mg\,{\sc ii}. Together with the spectral and atmospheric comparisons, this supports the interpretation that native-grid evaluation avoids treating interpolated fine-grid values as independent local constraints.


\section{Conclusions}

We implemented a multi-resolution, spatially coupled, depth-stratified inversion formalism in the non-LTE code \texttt{STiC} and evaluated it using synthetic observations from a 3D rMHD atmosphere representative of coordinated IRIS, CRISP, and CHROMIS measurements. We compared a spatially undegraded baseline (\textsc{Ideal}), conventional interpolation onto the finest common grid (\textsc{Standard}), and operator-aware inversion on the native observational grids (\textsc{Coupled}).

The \textsc{Standard} inversion produced systematically larger spectral residuals than \textsc{Ideal}, whereas \textsc{Coupled} yielded residual distributions that were generally closer to, or shifted toward smaller values than, the \textsc{Ideal} distributions. Lower \textsc{Coupled} residuals do not, however, imply more accurate atmospheric recovery because spatial degradation reduces the fine-scale complexity of the fitted profiles. At the representative layer dominated by the coarsely sampled Mg\,{\sc ii} observations, \textsc{Standard} also showed larger temperature errors, weaker spatial rank correspondence, and stronger contrast compression, while \textsc{Coupled} remained substantially closer to \textsc{Ideal}. The effects of sampling disparity therefore become especially important when a coarsely sampled diagnostic dominates the sensitivity to a given atmospheric layer.

The magnetic-field results showed a different trade-off: \textsc{Coupled} reduced the pointwise error and improved spatial rank correspondence, but compressed the recovered contrast more strongly. Because \textsc{Coupled} also used spatial regularization and different LOS-regularization weights, these differences cannot be attributed uniquely to the multi-resolution operators. The result therefore reflects a trade-off between pointwise accuracy, spatial coherence, and recovery of the full magnetic dynamic range.

The spatial-frequency analysis explains these differences. Interpolation represents the coarsely sampled Mg\,{\sc ii} observations on the fine grid without adding independent high-frequency information, yet the \textsc{Standard} inversion treats the interpolated values as local constraints. Its undegraded Mg\,{\sc ii} synthesis consequently shows a severe spatial-power deficit relative to \textsc{Ideal}, which also propagates to Ca\,{\sc ii}~K despite its identical fine-grid input. \textsc{Coupled} preserves substantially more spatial power by comparing each window on its native grid. The smaller remaining deficit may reflect spatial regularization and multi-window atmospheric coupling.

The study is limited to one rMHD snapshot, observational setup, nominal S/N, and inversion configuration per strategy. Moreover, it compares complete configurations rather than isolating individual components: \textsc{Coupled} includes spatial regularization and uses weaker LOS penalties, while \textsc{Ideal} and \textsc{Standard} include intermediate spatial smoothing. Native-grid evaluation also gives coarsely sampled windows fewer residual elements and, all else being equal, a smaller aggregate contribution to the \textsc{Coupled} merit function.

Future work should test a broader range of magnetic morphologies, noise levels, spatial degradations, and diagnostic combinations, while separating the effects of the spatial operators from regularization. The method may be especially useful for combining finely sampled ground-based observations with coarser but complementary diagnostics, such as IRIS Mg\,{\sc ii}. Extension to ALMA would require consistent treatment of interferometric sampling and image reconstruction. Related applications have demonstrated spatial transformations and regularization in inversions of flaring, $\delta$-sunspot, and emerging-flux observations \citep{arramy2026,2026arXiv260819983K,grinonmarin2026}, although real data do not provide the known reference atmosphere available in this synthetic test. Overall, the coupled approach may be most useful when diagnostics with different native samplings provide complementary constraints on overlapping atmospheric layers.

\begin{acknowledgements}
The Institute for Solar Physics is supported by a grant for research infrastructures of national importance from the Swedish Research Council (registration number 2021-00169). 
APY acknowledges support from the Swedish Research Council (grant 2023-03313).
This project has been funded by the European Union through the European Research Council (ERC) under the Horizon Europe program (MAGHEAT, grant agreement 101088184).
The computations was enabled by resources provided by the National Academic Infrastructure for Supercomputing in Sweden (NAISS), partially funded by the Swedish Research Council through grant agreement no. 2022-06725, in particular at the PDC Centre for High Performance Computing (PDC-HPC) at the Royal Institute of Technology in Stockholm within the projects NAISS 2025/1-9 and 2026/1-20.
MC acknowledges support from the Research Council of Norway through its Centres of Excellence scheme, project number 262622, and computational resources provided by Sigma2, the National Infrastructure for High Performance Computing and Data Storage in Norway
IRIS is a NASA small explorer mission developed and operated by LMSAL with mission operations executed at NASA Ames Research Center and major contributions to downlink communications funded by ESA and the Norwegian Space Centre.
This research has made use of NASA’s Astrophysics Data System Bibliographic Services.
We acknowledge the community effort devoted to the development of the following open-source packages that were used in this work: \texttt{numpy} (\citep[\texttt{numpy.org}][]{numpy2020}), \texttt{matplotlib} \citep[\texttt{matplotlib.org}][]{hunter2007}, and \texttt{scipy} (\citep[\texttt{scipy.org}][]{scipy2020}).
\end{acknowledgements}

%
   \bibliographystyle{aa} 
   \bibliography{biblio.bib} 
%

\appendix
   \nolinenumbers


\section{Construction of the IRIS spatial PSF}
\label{App:iris_psf}

\begin{figure}
  \includegraphics[width=\hsize]{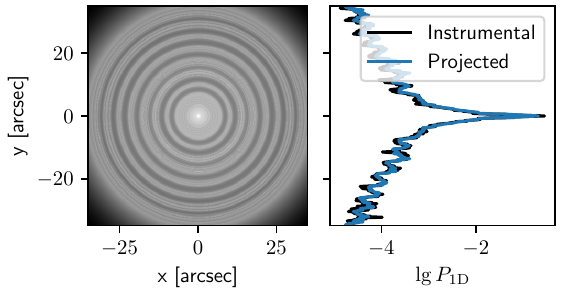}
  \caption{Decimal logarithm of the reconstructed two-dimensional IRIS PSF (left). Its projection onto the slit direction is shown by the blue line in the right panel, while the black line shows the one-dimensional PSF provided by the instrument team.}
  \label{Fig:iris_psf}
\end{figure}

The spatial PSF provided by the IRIS instrument team \citep{courrier2018} is one-dimensional and describes spatial smearing along the slit, and is intended for the deconvolution of single-slit spectra. In the present experiment, however, the atmosphere is static and the synthetic observations are constructed as a two-dimensional raster scan. The spatial degradation can therefore be represented by a two-dimensional PSF. To construct this PSF, we assume a circularly symmetric distribution, $P_{\rm 2D}(x,y)$, whose projection over the direction perpendicular to the slit reproduces the one-dimensional PSF provided by the instrument team. Specifically, we require
\begin{equation}
\label{eq:iris_psf_projection}
P_{\rm 1D}(y) \simeq \int P_{\rm 2D}(x,y)\,{\rm d}x,
\end{equation}
where $y$ denotes the spatial coordinate along the slit and $x$ the perpendicular coordinate. We represent the radial profile of $P_{\rm 2D}$ by a set of discrete radial samples, which are interpolated onto the two-dimensional spatial grid under the assumption of circular symmetry. These radial values are iteratively adjusted by minimizing the squared difference between the supplied one-dimensional PSF and the projection of the reconstructed two-dimensional PSF. During the optimization, $P_{\rm 2D}$ is constrained to remain normalized such that
\begin{equation}
\label{eq:iris_psf_normalization}
\iint P_{\rm 2D}(x,y)\,{\rm d}x\,{\rm d}y = 1.
\end{equation}
Figure~\ref{Fig:iris_psf} shows the resulting two-dimensional PSF and compares its projected one-dimensional profile with the PSF provided by the instrument team. This construction does not constitute an independent measurement of the two-dimensional IRIS PSF, but provides a circularly symmetric approximation whose projection along the slit is consistent with the supplied one-dimensional PSF.

\section{Validation of the resampling operator}
\label{App:binning_algorithm}

\begin{figure}
  \includegraphics[width=\hsize]{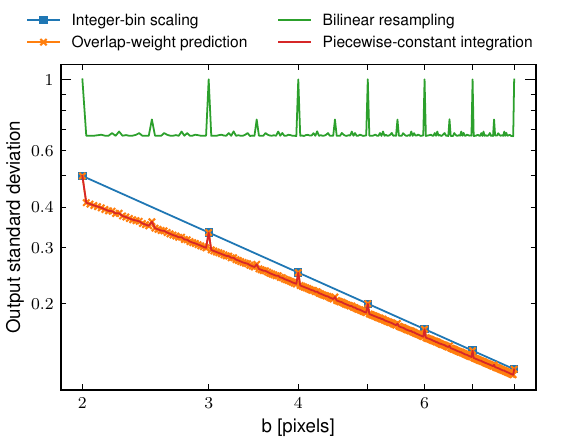}
  \caption{Predicted and measured standard deviations after resampling a $5040\times5040$ image of independent normally distributed samples using a scale factor $b$, which may be non-integer. The blue line shows the theoretical $1/b$ dependence for integer boxcar binning, where the scale factor is applied in both spatial directions. The orange line shows the standard deviation predicted from the area-overlap weights of the implemented resampling operator, while the red line shows the measured standard deviation. For comparison, the figure also shows the measured standard deviation obtained with bilinear interpolation.}
  \label{Fig:reb}
\end{figure}

The resampling operator $\mathbf{S}_w$ represents pixel integration and regridding while preserving the area-weighted mean intensity, and it is not restricted to integer scale factors. The operator reproduces the expected variance reduction when applied to statistically independent input samples. Concretely, each resampled (observed-grid) pixel value can be written as a weighted linear combination of model-grid values,

\begin{equation}
\label{eq:resampling_weights}
y_j \;=\; \sum_{k} s_{jk}\,x_k,
\end{equation}

where $s_{jk}$, the elements of $\mathbf{S}_w$, are the normalized overlap areas between output pixel $j$ and input pixel $k$.

For independent noise with variance $\sigma_x^2$ on the model grid, the variance after resampling is
\begin{equation}
\label{eq:noise_propagation}
\sigma_{y,j}^2 \;=\; \sigma_x^2 \sum_k s_{jk}^2,
\end{equation}
which implies an effective number of independent samples $N_{\rm eff}(j)=\left(\sum_k s_{jk}^2\right)^{-1}$. In the limit of uniform averaging over $N$ pixels ($s_{jk}=1/N$), Eq.~(\ref{eq:noise_propagation}) yields $\sigma_{y}=\sigma_x/\sqrt{N}$ as expected. This noise-propagation test is used to validate the averaging behavior of the resampling operator. In the synthetic-observation pipeline, however, Gaussian noise is added after applying the relevant spectral and spatial degradation operators and is defined directly on the resulting observational grid.

\section{Response functions}
\label{App:response_functions}

\begin{figure*}
  \includegraphics[]{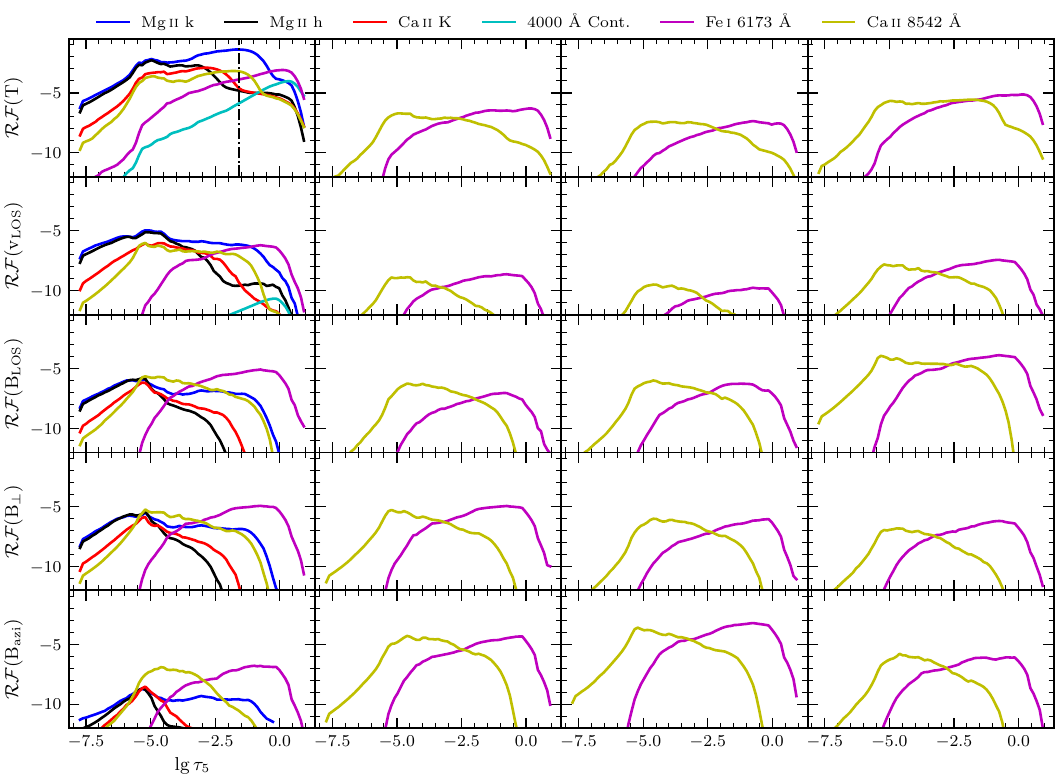}
  \caption{Optical depth-dependent wavelength integrated response functions of each of the six spectral windows to, from top to bottom, the temperature, line-of-sight velocity, line-of-sight magnetic field component, perpendicular to line-of-sight magnetic field component, and magnetic field azimuth. For each spatial pixel and optical depth, the absolute normalized response is integrated over wavelength. The colored curves show the median of the resulting values over all spatial pixels considered, corresponding to a subset of ten rows near the center of the FOV.}
  \label{Fig:rfs}
\end{figure*}

The sensitivity of the spectra to the various physical parameters along the line of sight can be characterized using response functions, which describe how each Stokes profile at each wavelength changes in response to a perturbation of a physical parameter at a given optical depth. Because the response functions depend on the atmospheric model, Fig.~\ref{Fig:rfs} provides a statistical characterization of the sensitivity of each spectral window. For each spatial pixel and optical depth, we integrate the absolute response over wavelength. We then calculate the median of the resulting wavelength-integrated absolute responses over all spatial pixels considered.

\section{Monochromatic map selection criteria}
\label{App:monochromatic_rfs}

\begin{figure}
  \includegraphics[width=\hsize]{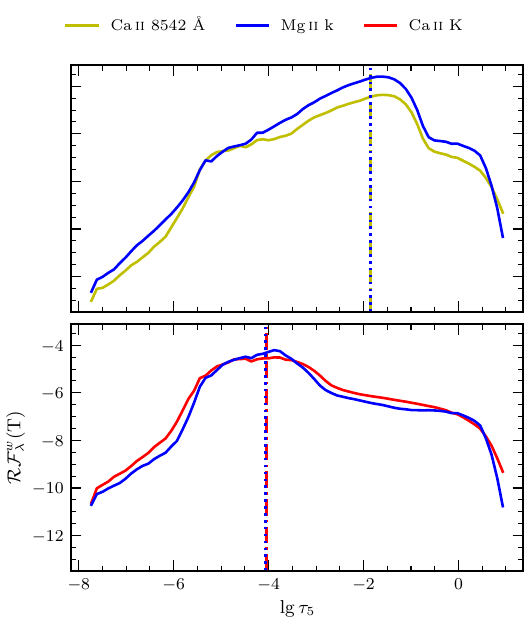}
  \caption{Optical depth-dependent monochromatic normalized response function to the temperature for the Ca\,{\sc ii}~8542~{\AA}, Mg\,{\sc ii}~k, and Ca\,{\sc ii}~K. The particular wavelengths were selected to show centers of gravity of the absolute monochromatic response functions close to the values of interest: $\langle\lg\tau_{5}\rangle=-1.85$ and $\langle\lg\tau_{5}\rangle=-4.05$. That condition is fulfilled for the lower atmospheric sample (top panel) at $\Delta\lambda\approx-0.51$~{\AA} in Ca\,{\sc ii}~8542~{\AA} and at $\Delta\lambda\approx-2.94$~{\AA} Mg\,{\sc ii}~k. For the upper atmospheric case (lower panel), it occurs at $\Delta\lambda\approx-0.16$~{\AA} for Ca\,{\sc ii}~K  and at $\Delta\lambda\approx-0.36$~{\AA} for Mg\,{\sc ii}~k. Vertical colored dotted and dash-dotted lines highlight the actual centers of gravity of the absolute monochromatic response functions for each monochromatic response function.}
  \label{Fig:monochromatic_rfs}
\end{figure}

The monochromatic maps compared in Figs.~\ref{Fig:monochromatic_observed_fits_low_ch} and \ref{Fig:monochromatic_observed_fits_upp_ch} represent samples from different spectral windows with similar overall temperature sensitivity to a selected optical depth. The two optical depths of interest were selected from Fig.~\ref{Fig:rfs} based on the Mg\,{\sc ii}~k temperature response: one where the relative contribution from the other spectral windows is smallest and another where it is largest. For each selected depth, we compared the normalized monochromatic temperature response functions of Ca\,{\sc ii}~8542~{\AA}, Mg\,{\sc ii}~k, and Ca\,{\sc ii}~K. Figure~\ref{Fig:monochromatic_rfs} shows the response functions at the wavelength positions whose centers of gravity are closest to the target optical depths.

\section{$v_{\rm LOS}$}
\label{App:vlos_results}

\begin{figure*}
  \includegraphics[width=1.0\textwidth]{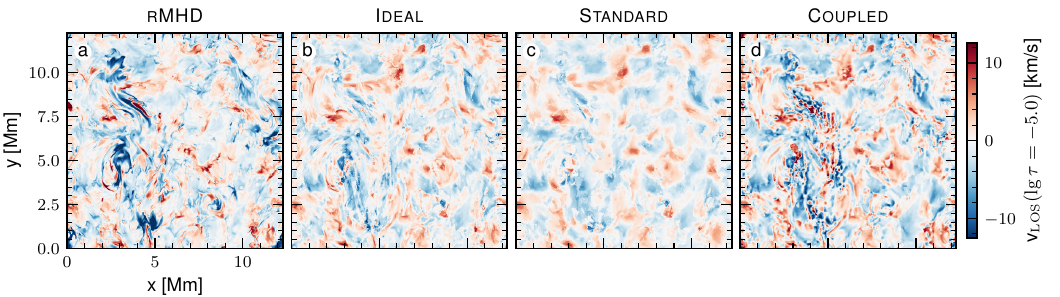}
\caption{Same as Fig.~\ref{Fig:isotau_maps_temp}, but for $v_{\rm LOS}$ at $\lg\tau_{5}=-5.0$. All panels use identical color limits.}
  \label{Fig:isotau_maps_vlos}
\end{figure*}

\begin{figure}
  \includegraphics[width=1.0\hsize]{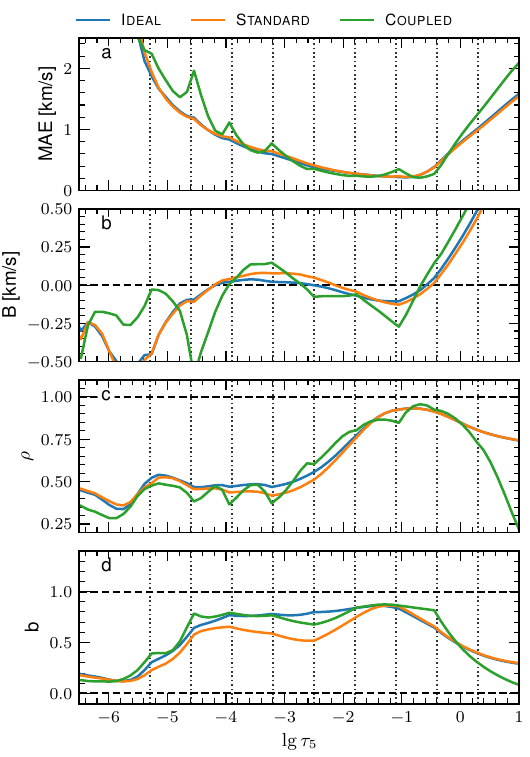}
\caption{Same as Fig.~\ref{Fig:stat_depth_temp}, but for $v_{\rm LOS}$.}
  \label{Fig:stat_depth_vlos}
\end{figure}

Figure~\ref{Fig:isotau_maps_vlos} shows the $v_{\rm LOS}$ map at $\lg\tau_{5}=-5.0$ for the rMHD atmosphere and the three inversion strategies. Visually, the inversions reproduce most of the large-scale spatial features. Regarding the small-scale variability, however, the \textsc{Standard} inversion shows weaker variations than \textsc{Ideal}, whereas \textsc{Coupled} shows stronger variations. Figure~\ref{Fig:stat_depth_vlos} quantifies these visual differences over the relevant optical-depth range. In contrast to the temperature case (see Sect.~\ref{Sect:atmospheric_comparison_tempvlos}), $v_{\rm LOS}$ shows more similar behavior across the three inversion strategies, with broadly comparable MAE and bias over much of the constrained range even though the \textsc{Coupled} displays larger localized deviations at some optical depths. The behavior of $\rho$ is more mixed: \textsc{Coupled} yields lower values in the uppermost layers but higher values over part of the intermediate atmosphere. In contrast, \textsc{Coupled} generally yields a larger $b$ than \textsc{Standard} over the intermediate optical-depth range, indicating less velocity-amplitude compression there.

Overall, these results indicate that the limited node-based parameterization common to all three inversions cannot fully represent the rapid variation of $v_{\rm LOS}$ along the LOS.

\end{document}